\documentclass[11pt,a4paper]{article}
\usepackage[margin=1.05in]{geometry}
\usepackage[T1]{fontenc}
\usepackage[utf8]{inputenc}
\usepackage{lmodern}
\usepackage{amsmath,amssymb,amsthm,mathtools}
\usepackage{graphicx,booktabs,array,float}
\usepackage[round,authoryear]{natbib}
\usepackage{setspace}
\usepackage[colorlinks=true,linkcolor=black,citecolor=blue,urlcolor=blue]{hyperref}
\newtheorem{theorem}{Theorem}[section]
\newtheorem{proposition}[theorem]{Proposition}
\newtheorem{corollary}[theorem]{Corollary}

\theoremstyle{remark}
\newtheorem{remark}[theorem]{Remark}

\newcommand{\E}{\mathbb E}
\newcommand{\PP}{\mathbb P}
\newcommand{\A}{\mathcal A}
\newcommand{\Lq}{\mathcal L}
\newcommand{\dist}{\operatorname{dist}}
\newcommand{\NumPositive}{138}
\newcommand{\NumNegative}{142}
\newcommand{\NumZero}{81}

\hypersetup{pdfauthor={},pdftitle={Exact finite superhedging on conditional return supports under trading constraints}}

\title{Exact finite superhedging on conditional return supports under trading constraints}


\title{Exact finite superhedging on conditional return supports under trading constraints}
\newif\ifblind
\blindfalse 
\ifblind
\author{}
\else
\author{Wenqing Zhang\\
	\small College of Mathematical Sciences, China Three Gorges University\\
	\small No. 8 Daxue Road, Yichang 443002, Hubei, China\\
	\small Corresponding author: \texttt{wqzhang1025@163.com}}
\fi
\date{}

\begin{document}
	\maketitle
%
%
%
%
%
%


\begin{abstract}
We study robust superhedging of physically settled puts in a discrete-time market with proportional transaction costs and bounded stock positions. Successive gross returns take values in a finite union of closed boxes. We prove an exact finite endpoint representation: at each observed history, one common position must cover every box still compatible with that history, and a finite-tree hedge extends to intermediate prices by interpolating the monetary value of the stock position. We also derive a finite-horizon recursion, a dual formula for bounded positions, and a bound on shortfall after a conditional-range exit. We apply the method to 361 near-at-the-money SPY, QQQ and IWM put observations and to separate historical ETF-path exercises. In the option sample, replacing paired marginal ranges by ranges conditional on the sign of the first return reduces mean superhedging capital by 24.83 basis points with bounded short positions and 58.33 basis points without short sales. The path exercises show that lower capital need not mean lower losses after a support exit. The empirical comparisons are retrospective and conditional on the stated trading rules; they do not identify market prices or provide statistical coverage guarantees.
\end{abstract}

\paragraph{Key messages}
\begin{itemize}
\item A finite union of return boxes admits an exact endpoint hedge.
\item Shared histories require one position across all compatible boxes.
\item Conditional ranges reduce capital but need not reduce losses outside support.
\item The ETF evidence is retrospective and conditional on stated trading rules.
\end{itemize}
\vspace{0.3em}

\section{Introduction}\label{sec:intro}

A support model specifies not only the range of each return but also which successive returns may occur together. For a put writer facing proportional transaction costs and stock-position limits, this distinction changes the paths against which the hedge must remain solvent. A product of marginal ranges admits every combination of returns, whereas retaining only observed return pairs can make the continuation after a first return appear known. The difficulty is informational as well as numerical. If two return boxes contain the same first-date stock price, the writer must choose one rebalancing position that works for both. Treating the boxes as separate scenarios with separate positions may strictly underestimate the superhedging capital. We ask when a continuous return support admits an exact finite representation and how the choice of support affects both the required capital and hedging losses outside the support.

We study a physically settled Bermudan put with two exercise opportunities and extend the model to a finite horizon. Stock trading has a proportional bid--ask spread, cash can be borrowed or lent, and stock holdings lie in a fixed bounded interval. The writer must remain solvent under both exercise and continuation. Our main result establishes that, when the support of successive gross returns is a finite union of closed rectangles, the superhedging capital on the continuous support equals that on a finite endpoint tree. A feasible finite-tree hedge extends to the continuous support by interpolating the monetary value of the stock position. We extend this result to a finite union of return boxes over an arbitrary finite horizon and derive a backward recursion. After each observed history, the recursion retains all boxes compatible with that history. The proof uses convexity on intervals where the compatible set is constant and monotonicity of the continuation value at their endpoints.

The finite representation allows us to examine how return supports and position constraints affect superhedging capital. For a product of return intervals, capital depends only on the endpoints. Under a short-sale prohibition, we derive an explicit capital formula when the support contains a minimal stock-price path whose discounted prices are nonincreasing. In this case, a cash-only strategy is optimal. We also obtain a finite dual representation and show that superhedging capital is nonincreasing, convex and piecewise affine in the short-sale limit. Although support inclusion orders capital under each position constraint, it does not determine how the capital difference between the two position regimes changes.

A reduction in superhedging capital does not necessarily imply a reduction in hedging losses outside the prescribed support. When the first return remains within its permitted range, we bound the discounted shortfall by the distance of the second return from its conditional range. If the continuation strategy contains a short stock position, the probability of leaving the support alone does not bound the expected shortfall. Since minimum-capital strategies need not be unique, we derive the minimum and maximum losses attainable on each evaluation path under the specified strategy extension. We also characterize the effect of additional initial capital while keeping stock positions unchanged.

The empirical study uses 361 historical near-at-the-money put contracts on SPY, QQQ and IWM to compare capital across support specifications and position constraints. Using the same 51 historical adjacent return pairs, replacing product ranges by ranges conditional on the sign of the first return reduces mean capital by 24.83 basis points with bounded short sales and 58.33 basis points without short sales. The change in the short-sale capital difference is positive for \NumPositive{} contracts, negative for \NumNegative{}, and zero to numerical tolerance for \NumZero{}. We further evaluate hedges for hypothetical at-the-money puts on 355 realized ETF paths over 2020--2025 and 45 paths in 2026. The results show that conditional supports can reduce capital while increasing hedging losses outside the support. For one QQQ path in 2026, the larger loss under the conditional support persists across all minimum-capital portfolios in the finite representation. Equalizing the initial funding reduces, but does not eliminate, this difference for the selected hedges. These results suggest that support calibration should account for both capital requirements and losses outside the support.

The remainder of the paper is organized as follows.
After reviewing the related literature in Section~\ref{sec:lit}, we formulate the constrained superhedging problem in Section~\ref{sec:model}.
In Section~\ref{sec:finite}, we establish the exact finite representation of the continuous-support problem and construct the corresponding hedging strategies.
Based on this representation, we derive a finite dual formula and study the effects of position constraints on superhedging capital and hedging losses in Section~\ref{sec:dual}.
These theoretical results form the basis of the empirical analysis in Section~\ref{sec:empirical}, where we examine how different return supports and position constraints affect capital requirements and realized hedging losses.
Section~\ref{sec:conclusion} concludes the paper.

\section{Related literature}\label{sec:lit}
Superhedging with transaction costs has an extensive literature. For American claims, \citet{CJ2001}, \citet{BT2005} and \citet{RZ2009} establish pricing and hedging results in general discrete markets. Their dual formulations account for the distinction between ordinary and randomized stopping rules. The simplex multipliers used below arise from a finite convex programme; we do not identify them with a risk-neutral probability on the original stock tree or claim a new general American-option duality.

Model uncertainty and portfolio constraints are also covered by more general results. \citet{BN2015} develop arbitrage and duality in nondominated discrete time. \citet{BHZ2015} study American-option hedging under model uncertainty, including discretization. \citet{FH2016} establish model-independent superhedging duality with portfolio constraints. \citet{HN2017} obtain bounds consistent with traded European option prices. \citet{CKT2017} treat robust pricing with convex transaction costs and trading constraints. Our finite dual is a computational specialization of convex minimax methods; the convexity of capital in a position limit is a parametric linear-programming property.

There is a separate question of how historical observations determine the set on which a hedge is required to work. \citet{Mykland2003} connect statistical prediction sets with worst-case hedging. \citet{OW2021} study statistical estimation and robustness of superhedging prices, and explain the limitations of empirical plug-in estimates. These works provide the statistical context for using historically fitted supports. Our range construction is not a new consistent estimator of an unknown support, and we establish no distribution-free coverage statement for financial returns.

A closely related line of work concerns dynamic programming and computation for superhedging with transaction costs. \citet{LV2023} establish a discrete-time dynamic programming principle in a general cost-process framework and give conditions under which conditional essential suprema and infima can be computed from conditional supports of price and volume processes. Their framework covers convex and non-convex transaction costs. More recently, \citet{LV2025} develop convergent numerical schemes for European claims under general cost processes. Their scheme approximates countable conditional supports by conditionally i.i.d. samples and proves convergence; their one-asset examples include proportional costs and a binomial put. \citet{LO2025} also give an explicit recursive construction of prices and optimal strategies for European claims under proportional costs. These works establish that dynamic programming and numerical or recursive computation of superhedging prices under transaction costs are not new in themselves. The result below addresses a different question. For a path support that is a finite union of return boxes, we prove an exact finite endpoint representation of the continuous-support problem. The construction imposes one common holding at every shared history, including histories compatible with more than one box, and extends the endpoint hedge to interior prices by interpolation of monetary stock positions. It also treats bounded stock positions and the intermediate exercise and physical-delivery obligations of a Bermudan claim. Thus the contribution is an exact support reduction and a strategy construction for this class of path-dependent supports, rather than a new general dynamic programming principle or a general numerical scheme.

\citet{PY2022} study financial risks under distributional uncertainty using nonlinear expectation. At the level of the market model, \citet{Zhang2026} studies finite-state asset pricing with bid--ask spreads, model uncertainty and short-sale constraints. They establish single- and multi-period no-arbitrage characterizations in terms of consistent price systems. The present paper addresses a different problem: the minimum capital needed to hedge a specified physically settled Bermudan put when the path support is a finite union of return boxes. It gives an exact reduction of this continuous-support problem and an explicit extension of the finite-tree strategy.

In a related frictionless setting, \citet{ZY2026} establish superhedging duality under model uncertainty with and without short-sale constraints. Their numerical application also shows that a cash-only put hedge can be optimal when short sales are prohibited. We do not claim that mechanism itself as new. Proposition~\ref{prop:multi} extends the lower-path argument to proportional transaction costs and a finite exercise calendar. No nonlinear independence assumption is imposed on the empirical ETF returns: a product support specifies permitted worst-case paths, rather than an empirical finding of independence.

\section{Market model}
\label{sec:model}

We first consider the two-period financial market model, with trading dates $t=0,1,2$, and the extension to an arbitrary finite exercise calendar is given in Section \ref{subsec:finite exercise calendar}.
We normalize the initial stock price to $S_0=1$, write $k>0$ for the normalized strike, and let $R_0,R_1>0$ be the cash growth factors. The first gross stock return is $s=S_1$ and the second is $g=S_2/S_1$. For $0\le\lambda<1$, define 
\begin{equation}\label{eq:AL}
 \A(z)=z+\lambda|z|,\qquad \Lq(z)=z-\lambda|z|.
\end{equation}
At time $t$, $S_t\A(z)$ is the cost of trading $z$ shares, and $S_t\Lq(z)$ is the liquidation value of a position of $z$ shares.
Let $h_0$ denote the stock position chosen at time $0$. If the option is not exercised at time $1$, the position is adjusted to $h_1(s)$.
We impose the position constraints
$$
h_0,h_1(s)\in H_\rho=[-\rho,U],\qquad \rho\ge0,\quad U>0,
$$
where $\rho$ and $U$ are the maximum short and long positions, respectively. In particular, $\rho=0$ prohibits short selling.
Cash may be borrowed or lent at the stated cash growth factors, with no additional borrowing or intermediate solvency constraints.

If the put is exercised at time $1$, the writer pays $k$ and receives one share. With initial capital $x$, the wealth after exercise can be denoted as
\begin{equation}\label{eq:WE}
 W_1^E(s)=R_0\bigl[x-\A(h_0)\bigr]-k+s\Lq(h_0+1).
\end{equation}
If exercise does not occur, the writer rebalances to $h_1(s)$. At maturity, let $a=1$ denote exercise and $a=0$ non-exercise. Then
\begin{equation}\label{eq:WT}
 W_2^a(s,g)=R_1\bigl[R_0[x-\A(h_0)]-s\A[h_1(s)-h_0]\bigr]
       -ak+sg\Lq\bigl[h_1(s)+a\bigr].
\end{equation}
We require solvency under both exercise and non-exercise, without imposing a model for the holder's exercise decisions.

Let $\Omega\subset(0,\infty)^2$ be the allowed set of return pairs and let $D$ be its first-coordinate projection. Define
\begin{equation}\label{eq:price}
\begin{split}
 \pi_\rho(\Omega)=\inf\{x\ge0:\;&h_0\in H_\rho,\ h_1:D\longrightarrow H_\rho
      \text{ is Borel measurable},\\
 & W_1^E(s)\ge0\quad(s\in D),\\
 & W_2^a(s,g)\ge0\quad((s,g)\in\Omega,\ a=0,1)\}.
\end{split}
\end{equation}
All comparisons hold $k,R_0,R_1,\lambda$ and $U$ fixed. 
Nonanticipativity requires the same position $h_1(s)$ for all continuation following $s$.

We assume that the return support has the form
\begin{equation}\label{eq:rect}
 \Omega=\bigcup_{j=1}^m [a_j,b_j]\times[c_j,d_j],
 \qquad 0<a_j\le b_j,\quad 0<c_j\le d_j.
\end{equation}
Let $X$ be the set of endpoints of the intervals $[a_j, b_j]$.
For each $x\in X$, let $E(s)$ consist of the endpoints $c_j,d_j$ of those rectangles for which $s\in[a_j, b_j]$. Then
\begin{equation}\label{eq:tree}
 X=\{a_j,b_j:1\le j\le m\},\qquad
 E(s)=\bigcup_{j:\,s\in[a_j,b_j]}\{c_j,d_j\},\quad s\in X.
\end{equation}
Thus, each distinct $s\in X$ gives a single first-date node. If several rectangles contain $s$ in their first-coordinate intervals, they share this node.
The resulting finite set of return pairs is denoted by 
\begin{equation}\label{eq:vertex}
 \Omega^v=\{(s,g):s\in X,\ g\in E(s)\}.
\end{equation}
The value $\pi_\rho(\Omega^v)$ is defined by the same wealth constraints, with one holding $h_1(s)$ for each $s\in X$.

\section{Finite representation of continuous supports}
\label{sec:finite}

The set $\Omega^v$ contains only finitely many return pairs. We show that it gives the same superhedging value as the full support $\Omega$, and then examine the role of the common-position constraint at shared first-date prices and extend the result to a finite exercise calendar.

\subsection{Exact finite representation in the two-period model}

We first consider the two-period model. The key step is to extend a feasible finite-tree hedge to all admissible first-date prices by interpolating the monetary stock position.

\begin{theorem}\label{thm:finite}
Under the support~\eqref{eq:rect} and the trading rules~\eqref{eq:AL}--\eqref{eq:price}, we have
\begin{equation}\label{eq:equal}
 \pi_\rho(\Omega)=\pi_\rho(\Omega^v).
\end{equation}
Both infima are attained.
\end{theorem}

\begin{proof}
Since $\Omega^v\subset\Omega$, restriction of a feasible continuous-support hedge gives 
$$\pi_\rho(\Omega^v)\le\pi_\rho(\Omega).$$
For the reverse inequality, let $(x,h_0,(h_s)_{s\in X})$ be a feasible hedge on $\Omega^v$, and write $X=\{s_1<\cdots<s_N\}$. 
For each pair of consecutive endpoints $p<q$ in $X$ with $(p,q)\subset D$, define, for $s\in [p,q]$,
\begin{align}\label{eq:interpolation}
	y(s)&=\frac{q-s}{q-p}\,p h_p
	+\frac{s-p}{q-p}\,q h_q,\\
	h_1(s)&=\frac{y(s)}s.\nonumber
\end{align}
At any isolated point $s\in D$, set $h_1(s)=h_s$.
It remains to verify that the resulting strategy is feasible on $\Omega$.
If a rectangle contains one point of $(p,q)$ in its first interval, it contains the whole interval $[p,q]$: otherwise one of its endpoints would lie strictly between $p$ and $q$. 

For fixed $h_0$, the condition $W_1^{E(s)}\ge 0$ is equivalent to $x\ge F_E(s)$, where
\begin{equation}\label{eq:FE}
 F_E(s)=\A(h_0)+\frac{k-s\Lq(h_0+1)}{R_0}.
\end{equation}
At maturity, write $y=s h_1(s)$
For $a\in \{0,1\}$, the positive homogeneity of $\A$ and $\Lq$, the condition $W_2^a(s,v)\ge 0$ is equivalent to $x\ge F_a(s,y;v)$, where
\begin{equation}\label{eq:Fmoney}
 F_a(s,y;v)=\A(h_0)+\frac{\A(y-sh_0)}{R_0}
              +\frac{ak-v\Lq(y+as)}{R_0R_1}.
\end{equation}
The function $F_E$ is affine in $s$, while $F_a(\cdot, \cdot;v)$ is convex for each fixed $v>0$ and $a\in\{0,1\}$.
Put $\theta=(q-s)/(q-p)$. The finite hedge gives $F_a(p,y_p;v)\le x$ and $F_a(q,y_q;v)\le x$ at both endpoints, with the same $h_0$. By convexity, we have
\[
 F_a\{s,\theta y_p+(1-\theta)y_q;v\}
 \le\theta F_a(p,y_p;v)+(1-\theta)F_a(q,y_q;v)\le x.
\]
For fixed $(s,y)$, $F_a(s,y;v)$ is affine in $v$, so its maximum on $[c_j,d_j]$ is attained at an endpoint. 
Thus the terminal wealth inequalities hold for every continuation in that rectangle. The early-exercise inequality follows in the same way from $F_E$.

The position bounds are preserved, since
\[
 -\rho p\le y_p\le Up,\quad -\rho q\le y_q\le Uq
 \quad\Longrightarrow\quad -\rho s\le y(s)\le Us.
\]
At a shared endpoint, the common holding $h_s$ satisfies all corresponding continuation constraints. 
No extension is needed across gaps in $D$. The resulting $h_1$ is Borel measurable, being piecewise a quotient of an affine function by $s>0$. Then the extension is feasible on $\Omega$, giving
\[
\pi_\rho(\Omega)\le \pi_\rho(\Omega^v).
\]
Together with the opposite inequality, this proves \eqref{eq:equal}.
On the finite tree, the required initial capital is the maximum of zero and finitely many continuous functions of the holdings.
Since the holdings belong to the compact set $H_\rho^{N+1}$, the minimum is attained. The extension above gives attainment on $\omega$.
This completes the proof.
\end{proof}

The finite representation preserves the trading constraints of the original model. The initial holding $h_0$ is common to all states, and the same continuation holding must be used whenever the first return is the same. Both conditions are essential for the equality.
For product supports, Theorem \ref{thm:finite} yields the following corollary: the superhedging capital depends only on the extreme returns in each period.

\begin{corollary}\label{cor:product}
Let $G_0,G_1$ be finite nonempty subsets of $(0,\infty)$ with endpoints $d_i=\min G_i$ and $u_i=\max G_i$. Then
\begin{equation}\label{eq:product}
 \pi_\rho(G_0\times G_1)
 =\pi_\rho(\{d_0,u_0\}\times\{d_1,u_1\})
 =\pi_\rho([d_0,u_0]\times[d_1,u_1]).
\end{equation}
In particular, adding interior return states to a product tree does not change capital.
\end{corollary}

\begin{proof}
Since
\[
\{d_0,u_0\}\times\{d_1,u_1\}
\subseteq G_0\times G_1
\subseteq[d_0,u_0]\times[d_1,u_1],
\]
monotonicity of $\pi_\rho$ gives
\[
\pi_\rho(\{d_0,u_0\}\times\{d_1,u_1\})
\le \pi_\rho(G_0\times G_1)
\le \pi_\rho([d_0,u_0]\times[d_1,u_1]).
\]
The first and last terms are equal by
Theorem~\ref{thm:finite}, which completes the proof.
\end{proof}

The equality of superhedging values does not imply that a finite-tree is already defined on the continuous support.
The interpolation in \eqref{eq:interpolation} extends a feasible hedge on the endpoint tree to the continuous support without increasing the initial capital.
We next examine the role of the common holding $h_1(s)$ at shared first-date returns. The following proposition shows that allowing different holdings at the same first-date return can strictly reduce the superhedging capital.

\begin{proposition}\label{prop:shared}
Let $k=R_0=R_1=1$, $\lambda=0$, and $H_\rho=[-1,2]$. For
\[
 \Omega=[0.8,1]\times\{0.8\}\ \cup\ [1,1.2]\times\{1.2\},
\]
the superhedging capital is $\pi_\rho = 0.1$ when trading decisions depend only on observed prices. If the trader also observes at time $1$ which rectangle contains the return pair, the minimum capital is zero.
\end{proposition}

\begin{proof}
At $s=1$, the common holding $z=h_1(1)$ must satisfy the terminal constraints for $(g,a)=(0.8,1)$ and $(1.2,0)$, Thus
\[
 x\ge 0.2+ 0.2z,\qquad x\ge -0.2z,
\]
which gives $x\ge 0.1$. Conversely, the finite-tree strategy
\[
 x=0.1,\quad h_0=-1,\quad
 h_{0.8}=-1,\quad h_1=-0.5,\quad h_{1.2}=2
\]
satisfies all endpoint constraints.
By Theorem~\ref{thm:finite}, it extends to a feasible hedge on $\Omega$. Hence $\pi_\rho(\Omega)=0.1$.

Now suppose that the trader also observes the rectangle label at time $1$. Take $x=0$ and $h_0=-1$.
On the first rectangle, set $h_1(s)=-1$.
On the second rectangle, set
\[
s h_1(s)=12(s-1),\qquad 1\le s\le1.2.
\]
These holdings belong to $[-1,2]$, and $W_1^E(s)=0$ throughout $\Omega$. On the first rectangle,
\[
W_2^0(s,0.8)=1-0.8s\ge0,\qquad
W_2^1(s,0.8)=0.
\]
On the second rectangle,
\[
W_2^0(s,1.2)=1.4(s-1)\ge0,\qquad
W_2^1(s,1.2)=2.6s-2.4\ge0.
\]
At $s=1$, the two rectangles use different holdings, $-1$ and $0$, respectively. The strategy is therefore feasible under the additional information, but not under the original information structure. Since $x\ge0$, the minimum capital in this case is zero.
\end{proof}

Proposition \ref{prop:shared} is constructed rather than based on market data.
It illustrates the importance of preserving common holdings at shared first-date prices. When historical return pairs have distinct first-date returns, the resulting empirical support also assigns a unique continuation to each observed first-date return. This does not imply predictability of future market returns.

\subsection{Finite representation for multi-period return supports}
\label{subsec:finite exercise calendar}

We next extend the finite-representation result to a general finite horizon.
Consider trading dates $0,\ldots,T$, deterministic cash factors $R_t>0$. Let $g_t=\frac{S_{t+1}}{S_t}$ denote the gross return over period $t$.
We assume that the support $\Omega$ of the return vector $(g_0,\cdots, g_{T-1})$ is a finite union of boxes:
\begin{equation}\label{eq:boxes}
 \Omega=\bigcup_{j=1}^m\prod_{t=0}^{T-1}I_{jt},\qquad
 I_{jt}=[d_{jt},u_{jt}]\subset(0,\infty).
\end{equation}
The put may be exercised at dates $1,\ldots,T$, followed by immediate liquidation. At each trading date, the writer chooses a stock position in $H_\rho$ based on only the observed stock-price history. After observing returns $g_0,\ldots,g_{t-1}$, define
\begin{equation}\label{eq:active}
	\begin{aligned}
		A_t&=\{j:g_i\in I_{ji}\text{ for all }0\le i<t\},\\
		D_t(A)&=\bigcup_{j\in A}I_{jt},\\
		\Gamma_t(A,g)&=\{j\in A:g\in I_{jt}\}.
	\end{aligned}
\end{equation}
Here, $A_t$ is the set of box indices consistent with the observed return history, $D_t(A)$ is the set of possible returns given the index set $A$, and $\Gamma_t(A,g)$ gives the remaining indices after observing a new return $g$. In particular, $A_0=\{1,\ldots,m\}$ and $A_{t+1}=\Gamma_t(A_t,g_t)$.
We next establish an exact finite-tree representation of the superhedging problem and derive a backward recursion of the superhedging capital.

\begin{theorem}
	\label{thm:boxes}
Let $\Omega$ be given by~\eqref{eq:boxes}. Construct a finite tree by retaining, at each date $t<T$ and after each observed history with compatible set $A$, the returns
\begin{equation}\label{eq:activeends}
	X_t(A)=\{d_{jt},u_{jt}:j\in A\}.
\end{equation}
For each $g\in X_t(A)$, the compatible set is updated to $\Gamma_t(A,g)$. Each observed return history has a single trading decision. Then the superhedging value on this finite tree equals $\pi_\rho(\Omega)$, and both infima are attained.
	
The common value can be computed by backward recursion.
Let $V_t^A(p,y)$ denote the minimum cash required at date $t$, before exercise or rebalancing, where $p$ is the current stock price and $y$ is the monetary value of the stock position carried into date $t$. At maturity,
\begin{equation}\label{eq:VT}
	V_T^A(p,y)=\max\{-\Lq(y),\ k-\Lq(y+p)\}.
\end{equation}
For $1\le t<T$,
\begin{equation}\label{eq:generalback}
	\begin{split}
		V_t^A(p,y)=\max\biggl\{k-\Lq(y+p),\
		\min_{-\rho p\le z\le Up}\biggl[
		\A(z-y)+\frac1{R_t}\max_{g\in X_t(A)}
		V_{t+1}^{\Gamma_t(A,g)}(pg,gz)\biggr]\biggr\}.
	\end{split}
\end{equation}
At $t=0$, the exercise term is omitted, and
\[
\pi_\rho(\Omega)=\max\{0,V_0^{A_0}(1,0)\}.
\]
\end{theorem}

\begin{proof}
The self-financing and settlement conditions yield a backward recursion for the full-support problem, with $\sup_{g\in D_t(A)}$ in place of $\max_{g\in X_t(A)}$ in~\eqref{eq:generalback}.
Indeed, rebalancing from the monetary position $y$ to $z$ incurs a cost $\A(z-y)$, while the next return $g$ changes the stock price and the monetary position to $pg$ and $gz$, respectively.

We show by backward induction that $V_t^A$ is finite and convex jointly in $(p,y)$, and that $V_t^A\le V_t^{A'}$ whenever $A\subset A'$. 
These properties hold at maturity by~\eqref{eq:VT}. 
Suppose they hold at $t+1$. For fixed $g$, the set $\Gamma_t(A,g)$ is fixed, so
\[
 (p,z)\longmapsto V_{t+1}^{\Gamma_t(A,g)}(pg,gz)
\]
is convex. 
Taking the supremum over $g$ and adding $\A(z-y)$ gives a jointly convex function of $(p,y,z)$. Minimization over $-\rho p\le z\le Up$ preserves convexity in $(p,y)$, as does taking the maximum with $k-\Lq(y+p)$.
Finiteness follows from the bounded return sets, the induction hypothesis, and the compact position constraint.
If $A\subset A'$, then $D_t(A)\subset D_t(A')$ and $\Gamma_t(A,g)\subset \Gamma_t(A',g)$ for every $g\in D_t(A)$.
By the induction hypothesis,
\[
V_{t+1}^{\Gamma_t(A,g)}(pg,gz) \le V_{t+1}^{\Gamma_t(A',g)}(pg,gz).
\]
Taking the respective suprema, minimizing over the same admissible positions, and then taking the maximum with the exercise requirement gives $V_t^A\le V_t^{A'}$.

It remains to reduce the supremum over $g$. Partition $D_t(A)$ at all points of $X_t(A)$. On an interval $(a,b)\subset D_t(A)$ between consecutive endpoints, the set $B=\Gamma_t(A,g)$ is constant for $g\in(a,b)$. Because the intervals are closed,
\[
 B\subset\Gamma_t(A,a),\qquad B\subset\Gamma_t(A,b).
\]
For fixed $(p,z)$ the function $v\mapsto V_{t+1}^{B}(pv,vz)$ is convex. At $g=\theta a+(1-\theta)b$ it is therefore at most 
\[
 \theta V_{t+1}^{B}(pa,az)+(1-\theta)V_{t+1}^{B}(pb,bz)
 \le\max_{v\in\{a,b\}}V_{t+1}^{\Gamma_t(A,v)}(pv,vz).
\]
Isolated allowed returns are already endpoints. This proves equality of the full supremum and the finite maximum in~\eqref{eq:generalback}. Backward induction proves the equality of initial values.

The finite maxima have continuous finite convex constituents on $p>0$. After writing $z=p\eta$ with $\eta\in[-\rho,U]$, their minima are over a fixed compact interval. 
These minima are attained. By continuity of the objective and compactness of the admissible interval, the smallest minimizer is a Borel measurable function of the state variables.
The selected position depends only on $(t,p,y,A)$, all determined by the observed history and the current portfolio. 
The recursion then gives a feasible strategy on every path of~\eqref{eq:boxes}. The finite-tree minimum is also attained, since the holding constraints are compact and the capital requirement is continuous.
\end{proof}

\begin{remark}
The endpoint reduction does not require convexity in the return over the entire set $D_t(A)$.
It uses convexity on intervals where the compatible set is constant and monotonicity at their endpoints. Replacing the union of boxes by the product of its marginal ranges loses this conditional structure. 
\end{remark}

We next consider the effect of a short-sale prohibition. 
For a single return box, with $I_t=[d_t,u_t]$, we derive an explicit formula for the superhedging capital and give a condition under which a cash-only strategy is optimal.

\begin{proposition}\label{prop:multi}
If short sales are prohibited and $d_t\le R_t$ for every $t=0,\ldots,T-1$, then 
\begin{equation}\label{eq:cash}
 \pi_0=\max\left\{0,\ \max_{1\le t\le T}
       \frac{k-(1-\lambda)\prod_{i=0}^{t-1}d_i}
            {\prod_{i=0}^{t-1}R_i}\right\}.
\end{equation}
The value in~\eqref{eq:cash} is attained with zero stock holdings.
\end{proposition}

\begin{proof}
The zero-stock strategy requires the right-hand side of~\eqref{eq:cash}, and is feasible, since the stock price at date $t$ is at least $\prod_{i<t}d_i$. 

For the reverse inequality, consider the path $g_i=d_i$ for every $i$. Since $d_i\le R_i$, the discounted bid stock price is nonincreasing along this path. 
With nonnegative stock holdings, rebalancing at the bid cannot create discounted wealth, and trading at the actual spread can only reduce it.
Thus the discounted bid-marked value of any such strategy before settlement is at most its initial capital $x$. Exercise at date $t$ adds one share and deducts $k$, so solvency implies
\[
 x\ge\frac{k-(1-\lambda)\prod_{i<t}d_i}{\prod_{i<t}R_i}.
\]
Taking the maximum over $t$ and using $x\ge0$ proves~\eqref{eq:cash}.
\end{proof}

\begin{remark}
For the original two-period product model, Proposition~\ref{prop:multi} gives
\[
\pi_0=\max\left\{0,\frac{k-(1-\lambda)d_0}{R_0},
\frac{k-(1-\lambda)d_0d_1}{R_0R_1}\right\}.
\]
The formula depends on the lower path and the exercise dates, rather than on how many intermediate return states are inserted.

The same argument applies to a two-period support that is a finite union of boxes, provided it contains a componentwise minimal path. More precisely, suppose that $(s_*,g_*)\in\Omega$ satisfies
\[
s_*\le s,\qquad s_*g_*\le sg
\quad\text{for every }(s,g)\in\Omega,
\qquad s_*\le R_0,\quad g_*\le R_1.
\]
Then
\[
\pi_0(\Omega)=
\max\left\{0,\frac{k-(1-\lambda)s_*}{R_0},
\frac{k-(1-\lambda)s_*g_*}{R_0R_1}\right\},
\]
and the cash-only strategy attains this value. Indeed, every permitted path has stock prices at least $s_*$ at the first exercise date and $s_*g_*$ at maturity, so the displayed cash amount is sufficient. Conversely, restricting any feasible no-short-sale strategy to $(s_*,g_*)$ gives the lower bound, since the discounted bid price along this path is nonincreasing. This condition will be checked for each support used in the historical capital calculations.
\end{remark}

\section{Duality, position limits and shortfall}\label{sec:dual}

Building on the finite representation established in Section \ref{sec:finite}, we derive a dual formulation of the superhedging problem, and examine how position limits affect the required capital.
We then study the shortfall arising outside the prescribed support and consider the selection of minimum-capital hedges.

\subsection{Finite duality and the effect of position limits}
We first express the finite-tree superhedging problem in a form suitable for duality. Let $s_i$, $i=1,\ldots,N$, denote the distinct first-date nodes, and write $h=(h_0,h_{s_1},\ldots,h_{s_N})$ for the holding vector. Since
\[
\A(u)=\max_{e\in\{-1,1\}}(1+\lambda e)u,
\qquad
-\Lq(u)=\max_{e\in\{-1,1\}}(-1+\lambda e)u,
\]
each capital requirement is convex and piecewise affine in the holdings.

We distinguish the affine constraints arising from early exercise and those arising from terminal solvency.
Let $J_E$ and $J_T$ denote their respective index sets.
For an early exercise constraint at $s_i$, indexed by $j\in J_E$, the choices $e,v\in\{-1,1\}$ give
\begin{align*}
	\beta_j&=\frac{k+s_i(-1+\lambda v)}{R_0},\\
	\alpha_{j0}&=1+\lambda e+
	\frac{s_i(-1+\lambda v)}{R_0},
\end{align*}
with $\alpha_{j\ell}=0$ for $\ell=1,\ldots,N$.

For a terminal constraint after $(s_i,g)$, indexed by $j\in J_T$, let $a\in\{0,1\}$ indicate non-exercise or exercise, respectively. 
For $e,z,v\in \{-1,1\}$, the coefficients are 
\begin{align*}
	\beta_j&=\frac{a\{k+s_i g(-1+\lambda v)\}}
	{R_0R_1},\\
	\alpha_{j0}&=1+\lambda e-
	\frac{s_i(1+\lambda z)}{R_0},\\
	\alpha_{ji}&=\frac{s_i(1+\lambda z)}{R_0}
	+\frac{s_i g(-1+\lambda v)}{R_0R_1},
\end{align*}
with $\alpha_{j\ell}=0$ for $\ell\notin\{0,i\}$.

Let $J=J_E\cup J_T\cup\{j_0\}$, where $j_0$ indexes the zero function, with
$\alpha_{j_0}=0$ and $\beta_{j_0}=0$.
Including all sign combinations, we obtain
\begin{equation}\label{eq:affine}
	\pi_\rho(\Omega)=
	\min_{h\in[-\rho,U]^{N+1}}
	\max_{j\in J}(\beta_j+\alpha_j\cdot h).
\end{equation}

\begin{proposition}
	\label{prop:dual}
Let $\Delta_J=\{q_j\ge0:\sum_jq_j=1\}$ and $m_\ell(q)=\sum_jq_j\alpha_{j\ell}$. Then
\begin{equation}\label{eq:dual}
 \pi_\rho(\Omega)=\max_{q\in\Delta_J}
 \left\{\sum_jq_j\beta_j+
        \sum_{\ell=0}^{N}\min[-\rho m_\ell(q),Um_\ell(q)]\right\}.
\end{equation}
The maximum is attained. 
For fixed support, capital is nonincreasing, convex and piecewise affine in $\rho$ on each bounded interval.
\end{proposition}

\begin{proof}
The function $\sum_j q_j(\beta_j+\alpha_j\cdot h)$ is bilinear and continuous on the product of the compact convex sets $\Delta_J$ and $[-\rho,U]^{N+1}$. By the minimax theorem, we may interchange the minimum and maximum. Minimizing over each coordinate of $h$ then gives~\eqref{eq:dual}.

Writing $u^+=\max(u,0)$, define 
\[
D(q)=\sum_jq_j\beta_j
	+U\sum_\ell\min\{m_\ell(q),0\},\quad 
	\Phi(q)=\sum_\ell m_\ell(q)^+.
\]
Then~\eqref{eq:dual} becomes 
\begin{equation}\label{eq:Dphi}
	\pi_\rho(\Omega)=\max_{q\in\Delta_J}\{D(q)-\rho\Phi(q)\}.
\end{equation}
Since $\Phi(q)\ge0$, the objective is affine and nonincreasing in $\rho$ for each fixed $q$. 
The maximum of these nonincreasing affine functions is convex and nonincreasing. To see that it is piecewise affine, partition $\Delta_J$ according to the signs of $m_\ell(q)$. On each resulting polytope, $D(q)-\rho\Phi(q)$ is affine in $q$ for fixed $\rho$, and its maximum is attained at a vertex. Since there are only finitely many such vertices, $\pi_\rho(\Omega)$ is the maximum of finitely many affine functions of $\rho$.
\end{proof}

The weights $q_j$ correspond to the affine solvency constraints rather than the original stock-price paths. 
The following corollary gives bounds on the reduction in superhedging capital when the short-sale limit is relaxed.

\begin{corollary}\label{cor:saving}
Let $q_0$ and $q_\rho$ be maximizers in~\eqref{eq:Dphi} for $\rho=0$ and $\rho>0$, respectively. Then
\begin{equation}\label{eq:saving}
 \rho\Phi(q_\rho)\le\pi_0(\Omega)-\pi_\rho(\Omega)
                         \le\rho\Phi(q_0).
\end{equation}
Moreover, $\pi_0(\Omega)-\pi_\rho(\Omega)$ is nondecreasing and concave in $\rho$.
\end{corollary}
\begin{proof}
By the optimality of $q_0$ and $q_\rho$,
\[
\begin{aligned}
	\pi_\rho(\Omega)
	&\ge D(q_0)-\rho\Phi(q_0)
	=\pi_0(\Omega)-\rho\Phi(q_0),\\
	\pi_0(\Omega)
	&\ge D(q_\rho)
	=\pi_\rho(\Omega)+\rho\Phi(q_\rho).
\end{aligned}
\]
These inequalities give~\eqref{eq:saving}.
Proposition~\ref{prop:dual} shows that $\pi_\rho(\Omega)$ is nonincreasing and convex in $\rho$. Subtracting it from the constant $\pi_0(\Omega)$ gives a nondecreasing, concave function.
\end{proof}

\begin{remark}
	For nested supports $\Omega_C\subset\Omega_R$, define
	\begin{equation}\label{eq:interaction}
		I(\Omega_C,\Omega_R)=
		[\pi_0(\Omega_R)-\pi_1(\Omega_R)]-
		[\pi_0(\Omega_C)-\pi_1(\Omega_C)].
	\end{equation}
	Although enlarging the support cannot decrease
	the superhedging capital under either position
	constraint, the sign of $I(\Omega_C,\Omega_R)$
	need not be fixed. Supplementary Appendix A gives a constructed example
	with a strictly negative value, while the numerical results below exhibit
	both signs. Here $\pi_1$ corresponds to a
	one-share short limit.
\end{remark}

\subsection{A bound outside a conditional range}

We next study the shortfall of a hedge that is feasible on the prescribed support when the realized second return falls outside its conditional range. 
We first bound the shortfall in terms of the distance to that range, and then show that the probability of leaving the support alone does not, in general, control its expected size.
Let $(x,h_0,h_1)$ be the extension of a feasible endpoint hedge in Theorem~\ref{thm:finite}. For $s\in D$, denote the permitted second returns by
\[
 C(s)=\bigcup_{j:\,s\in[a_j,b_j]}[c_j,d_j].
\]
For any positive $s,g$ at which a position is specified, define the discounted shortfall by
\begin{equation}\label{eq:loss}
 Z(s,g)=\max\left\{0,-\frac{W_1^E(s)}{R_0},
                  -\frac{W_2^0(s,g)}{R_0R_1},
                  -\frac{W_2^1(s,g)}{R_0R_1}\right\}.
\end{equation}
All three terms are discounted to date $0$.
Thus, $Z(s,g)$ measures the largest discounted shortfall among the three settlement obligations.

\begin{proposition}\label{prop:loss}
For $s\in D$ and $g>0$,
\begin{equation}\label{eq:lossbound}
 Z(s,g)\le\frac{s}{R_0R_1}
       \max_{a=0,1}|\Lq\{h_1(s)+a\}|\,\dist(g,C(s)).
\end{equation}
Consequently, for any admissible extension of the hedge to first-date prices outside $D$, and under any law of $(S_1,S_2/S_1)$,
\begin{equation}\label{eq:prob}
 \PP(Z>0)\le\PP\bigl((S_1,S_2/S_1)\notin\Omega\bigr)
\end{equation}
The probability on the right depends on the law
of returns.
\end{proposition}

\begin{proof}
	Fix $s\in D$ and write $z=h_1(s)$.
	Since $C(s)$ is nonempty and compact, there exists $g_*\in C(s)$ such that
	\[
	|g-g_*|=\dist(g,C(s)).
	\]
	For $a=0,1$, equation~\eqref{eq:WT} gives
	\[
	W_2^a(s,g)-W_2^a(s,g_*)
	=s\Lq(z+a)(g-g_*).
	\]
	Since $(s,g_*)\in\Omega$, feasibility of the hedge implies $W_1^E(s)\ge0$ and $W_2^a(s,g_*)\ge0$ for $a=0,1$. Moreover, $W_1^E(s)$ does not depend on $g$.
	Consequently,
	\[
	\left(-\frac{W_2^a(s,g)}{R_0R_1}\right)^+
	\le
	\frac{s}{R_0R_1}|\Lq(z+a)|\,|g-g_*|,
	\qquad a=0,1.
	\]
	Taking the maximum over the two terminal
	exercise decisions and using the definition
	of $Z$ proves~\eqref{eq:lossbound}.
	For every $(s,g)\in\Omega$, feasibility gives
	$Z(s,g)=0$. Hence
	\[
	\{Z>0\}\subseteq
	\{(S_1,S_2/S_1)\notin\Omega\},
	\]
	which proves~\eqref{eq:prob}.
\end{proof}

Since $h_1(s)\in[-\rho,U]$ and $a\in\{0,1\}$,
we have
\[
|\Lq\{h_1(s)+a\}|
\le (1+\lambda)\{\max(\rho,U)+1\}.
\]
Consequently,~\eqref{eq:lossbound} yields
\[
\E[Z\mathbf1_{\{S_1\in D\}}]
\le {}\frac{(1+\lambda)\{\max(\rho,U)+1\}}
	{R_0R_1}\times\E\left[
S_1\dist(S_2/S_1,C(S_1))
\mathbf1_{\{S_1\in D\}}\right].
\]
Thus, the expected shortfall on $\{S_1\in D\}$
is finite whenever the expectation on the right
is finite. The estimate does not cover paths
with $S_1\notin D$.
The bound above depends on the magnitude of the deviation from $C(S_1)$, not merely on whether the return leaves the support. 
The following proposition shows that a fixed support-exit probability does not, in general, yield a uniform bound on the expected shortfall.

\begin{proposition}\label{prop:noexpectation}
Suppose the extended hedge has $h_1(s_*)<0$ at some $s_*\in D$. For every $0<\alpha<1$, there are laws with support-exit probability exactly $\alpha$ and arbitrarily large expected discounted shortfall.
\end{proposition}

\begin{proof}
	Choose any $(s_0,g_0)\in\Omega$ and place mass $1-\alpha$ at this point and mass $\alpha$ at $(s_*,M)$, where $M>\max C(s_*)$.
	At the latter point, the non-exercise term in $Z$ satisfies
	\[
	-\frac{W_2^0(s_*,M)}{R_0R_1}
	=c_*-\frac{s_*M}{R_0R_1}
	\Lq\{h_1(s_*)\},
	\]
	where $c_*$ is independent of $M$.
	Since $\Lq\{h_1(s_*)\}=(1+\lambda)h_1(s_*)<0$, this term tends to $+\infty$ as $M\to\infty$.
	At $(s_0,g_0)$ the shortfall is zero.
	Consequently, $\E Z\to\infty$, whereas the support-exit probability remains exactly $\alpha$.
\end{proof}

\subsection{Selection among minimum-capital strategies}

The minimum superhedging capital need not determine a unique hedging strategy. We examine the range of shortfalls among strategies attaining this capital and specify a rule for selecting one of them.
Let $c_j(h)=\beta_j+\alpha_j\cdot h$ be the affine requirements in
\eqref{eq:affine}, and let $x_*=\pi_\rho(\Omega)$. Define
\[
 K_* =\{h\in[-\rho,U]^{N+1}: c_j(h)\le x_*\text{ for every }j\in J\}.
\]
Thus, $K_*$ is the set of all stock-position vectors that superhedge the claim with the minimum initial capital $x_*$.
The interpolation in Theorem~\ref{thm:finite}, with the nearest-boundary holding outside $D$, is linear in the node holdings at every fixed positive first return. Consequently, at a fixed evaluation path $(s,g)$, the loss is
\[
 Z_{x_*}(h;s,g)=\max_{\ell\in M}\{b_\ell(s,g)+a_\ell(s,g)\cdot h-x_*\},
\]
where $M$ is finite and includes the zero loss. These coefficients are obtained by substituting the interpolated holding into the wealth equations and expanding the absolute values.

\begin{proposition}\label{prop:selection}
The set $K_*$ is a nonempty compact polytope. 
For any fixed path $(s,g)$, both the minimum and maximum of $Z_{x_*}(h;s,g)$ over $K_*$ are attained. 
The minimum can be found by linear programming, while the maximum is obtained by maximizing each affine loss piece over $K_*$ and taking the largest value.
Moreover, for $h\in K_*$ and $\delta\ge0$,
\begin{equation}\label{eq:funding}
	Z_{x_*+\delta}(h;s,g)
	=\{Z_{x_*}(h;s,g)-\delta\}^+.
\end{equation}
\end{proposition}

\begin{proof}
The minimum in the finite superhedging problem is attained, so $K_*$ is nonempty. Since it is defined by finitely many linear inequalities and bounded position constraints, $K_*$ is a compact polytope.
To minimize the loss, introduce $z\ge0$ and impose
\[
z\ge b_\ell(s,g)+a_\ell(s,g)\cdot h-x_*,
\qquad \ell\in M.
\]
Minimizing $z$ over these constraints and $h\in K_*$ gives a linear programme.
For the maximum,
\[
\max_{h\in K_*}Z_{x_*}(h;s,g)
=
\max_{\ell\in M}\max_{h\in K_*}
\{b_\ell(s,g)+a_\ell(s,g)\cdot h-x_*\}.
\]
The extrema are attained by compactness.
Finally, increasing the initial capital by $\delta$ increases each discounted wealth by $\delta$, without changing the holdings.
Taking the positive part gives~\eqref{eq:funding}.
\end{proof}

\begin{remark}
The minimum and maximum losses in Proposition~\ref{prop:selection} are computed separately for each path, and the corresponding portfolios may differ across paths.
To select a single hedge, we first minimize $\sum_i|h_i|$ over $K_*$ and then minimize $h_0,h_{x_1},\ldots,h_{x_N}$ successively over the remaining minimizers.
This procedure determines a unique portfolio using only the fitted support and contract parameters.
	
For an equal-capital comparison, we retain the selected holdings and add cash to the cheaper hedge so that both are funded at $\max\{\pi_\rho(\Omega_R),\pi_\rho(\Omega_C)\}$.
The resulting shortfall is given by~\eqref{eq:funding}, without changing the stock holdings.
\end{remark}

\section{Data and empirical analysis}\label{sec:empirical}
\subsection{Data and support construction}
We use a fixed sample of 361 put observations carried forward from the earlier matched-contract study: 119 SPY, 122 QQQ and 120 IWM contracts, on 133 distinct entry dates. The archived v21--v22 selection protocol begins on the first Friday of each calendar year and advances in fourteen-calendar-day steps. On a scheduled date, it selects an at-the-money call and the put with the same strike and expiration, fourteen calendar days after entry. The strike must lie within 0.5\% of the ETF closing price. A retained pair must have positive bids, non-crossed bid--ask spreads, positive displayed bid and ask sizes, and positive open interest. Holding periods that cross a recorded ex-dividend date are excluded. This is the recovered historical protocol, not a new filter chosen after examining the capital results.

A row-level audit of the retained put extract confirms that all 361 records have fourteen calendar days to expiry, lie within the 0.5\% moneyness band, have positive bids and non-crossed spreads, and have positive displayed bid and ask sizes and positive open interest. All 361 also have positive recorded volume, although volume is not listed as an inclusion criterion in the recovered protocol. None of the retained holding periods crosses a public ex-dividend date. The normalized moneyness ranges from 0.99665 to 1.00278, with median 1.00000. By ETF, the minimum, median and maximum are 0.99850, 1.00011 and 1.00147 for SPY; 0.99838, 0.99999 and 1.00179 for QQQ; and 0.99665, 0.99966 and 1.00278 for IWM.

The sample is not random or exhaustive. The retained extract contains the put side only, so the same-strike call pairing required by the archived protocol cannot be independently rechecked from this extract. Nor does the archived record specify a deterministic tie-break when several strikes fall within the 0.5\% band. We therefore describe the observations as near-at-the-money matched puts, not as the nearest available strikes. A reconstructed schedule-level log covers 471 ETF-date slots; it identifies 361 retained records and classifies the non-retained slots using available underlying closes and dividend events. Four residual slots have both underlying closes and no recorded dividend crossing, but no retained option record; their specific exclusion reasons are not preserved. The complete candidate-level rejected-contract log is unavailable, and we do not infer those missing reasons.

In the capital calculation, the strike is normalized as $k=K/S_0$, and each contract is represented by two exercise opportunities: an intermediate exercise and rebalancing date seven calendar days after entry, followed by terminal exercise fourteen calendar days after entry. This is a two-date Bermudan specification, not a model of daily exercise for an American option. The option-chain files supplied by the author are annual Parquet files whose schema and organization match the Historical Options Dataset for SPY, QQQ and IWM assembled by Philipp D. Dubach and available through a GitHub preservation mirror \citep{Dubach2025,OptionsMirror2026}. The mirror identifies Philipp D. Dubach as the original dataset author, states that the archive was recovered from a surviving Git LFS copy and byte-verified, and describes the underlying data as end-of-day information originating from U.S. options exchanges. It does not identify the upstream data vendor or feed. We cite the dataset and preservation mirror, but do not attribute the quotes to a named vendor or claim independent exchange certification. Each retained record is matched uniquely on symbol, date, strike, put type, bid, ask and maturity to its source Parquet member. The retained extract includes the contract identifier, bid and ask sizes, trading volume and open interest. These quote fields are used for record matching and description; they do not enter the support construction or capital calculations. No quote is estimated or filled in.

The matching check establishes consistency with the supplied Parquet files, not the timing of the option quotes. The preservation mirror describes the option records as 4:00 p.m. ET end-of-day snapshots. We do not independently verify that the separately downloaded ETF close is timestamped identically. We therefore use observed premiums as descriptive information, not as executable prices, calibration targets or arbitrage tests. The supplementary package contains the selected raw rows and SHA-256 hashes of their source members, but not the complete third-party option-chain archives. The date-level screening audit and its limitations are detailed in Supplementary Appendix E.

The original ETF histories supply daily unadjusted closing prices. Returns are formed from the last available observation in each Friday-ended week. At entry, the last 53 completed weekly prices give 52 weekly gross returns. All endpoint and conditional-range calculations use this past window only. SPY and QQQ price files also contain dividend records; the IWM dividend fields are absent. We therefore independently retrieve public dividend events for all three ETFs and check each of the 361 holding intervals. None crosses a reported ex-dividend date. The extracted event list is a third-party history; it is not a reconstruction of exchange assignment records.

Cash factors for the historical comparison use the one-month Treasury yields recorded in the archived contract inputs. The stock half-spread is set to $\lambda=10^{-4}$, with $U=2$ and $\rho=0$ or $1$. The spread and position bounds are modelling assumptions, not measurements of the institutions trading these options. Using the same proxy cash rate for borrowing and lending is another simplification.

We use these weekly returns to construct product and conditional supports from the same adjacent return pairs.
Let $r_1,\ldots,r_{52}$ be the training gross returns in chronological order, and form the 51 adjacent pairs $(r_i,r_{i+1})$. Define
\begin{align}\label{eq:paired}
 a&=\min_{i\le51}r_i,& b&=\max_{i\le51}r_i,&
 c&=\min_{i\le51}r_{i+1},& d&=\max_{i\le51}r_{i+1},\\
 \Omega_R&=[a,b]\times[c,d].\nonumber
\end{align}
The first-coordinate samples exclude the final return; the second-coordinate samples exclude the first. This small difference from the original full-window product is recorded separately.

For $B_- =\{i\le51:r_i<1\}$ and $B_+=\{i\le51:r_i\ge1\}$, put
\[
 c_\pm=\min_{i\in B_\pm}r_{i+1},\qquad
 d_\pm=\max_{i\in B_\pm}r_{i+1}.
\]
Both groups contain at least three observations in every retained window. We use the conditional support
\begin{equation}\label{eq:conditional}
 \Omega_C=([a,1]\times[c_-,d_-])\ \cup\
           ([1,b]\times[c_+,d_+]).
\end{equation}
This support contains every training pair, satisfies $\Omega_C\subset\Omega_R$, and allows a range of continuations after a first return. At $s=1$ both continuation ranges apply and the position is common. Neither range is assigned a transition probability. The split at gross return one is fixed and is not selected to improve the results.

For the median product, let
\[
m_-=\operatorname{med}\{r_i:r_i<1\},\qquad
m_+=\operatorname{med}\{r_i:r_i\ge1\},
\]
where the medians use all 52 training returns. We set
\[
\Omega_M=\{m_-,m_+\}\times\{m_-,m_+\}.
\]
The extreme product replaces the two median return levels by the four levels consisting of the minimum, $m_-$, $m_+$ and maximum of the 52 returns. Corollary~\ref{cor:product} shows that this four-level product has the same capital as the product retaining only its two extreme levels, and as the corresponding continuous interval product. Hence its comparison with the median product changes the support bounds; it is not an effect of the number of interior states.

\begin{figure}[t]
\centering\includegraphics[width=\linewidth]{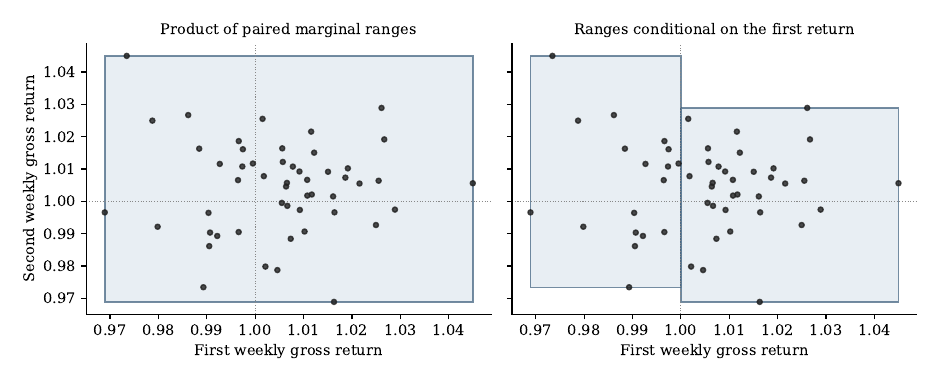}
\caption{The figure shows the 51 adjacent training pairs at the first SPY entry date (January 3, 2020) and compares paired marginal ranges with ranges conditional on the sign of the first return, retaining closed boundaries and a common position at the shared first return.}
\label{fig:support}
\end{figure}

\subsection{Rolling evaluation paths}
We retrieve unadjusted daily SPY, QQQ and IWM closes and dividend events from the public Yahoo Finance chart endpoint, and DGS1MO yields from FRED \citep{Yahoo2026,FRED2026}. The exact responses, retrieval metadata, URLs and SHA-256 checksums are archived. Data used for the later evaluation end on October 23, 2026. Across 1,748 overlapping SPY dates and 1,749 dates for each of QQQ and IWM, the public closes agree with the original histories to within $3\times10^{-5}$ dollars. This check concerns the underlying-price series; it does not verify the timing of the option quotes.

The later evaluation uses candidate entries every second Friday from January 2 to October 9, 2026. Rebalancing and maturity are seven and fourteen calendar days after entry. We exclude a period if a scheduled price is missing or an ex-dividend date falls after entry and no later than maturity; scheduled dates are not moved to obtain a usable path. There are 21 candidate dates per ETF and 15 retained dates per ETF, giving 45 ETF-period observations on 15 common dates. The exclusions are listed in the archive. For this exercise $k=1$ specifies a hypothetical at-the-money put, not a quoted option contract. Each support is fitted from the 52 completed weekly returns available before entry, and both projected cash factors are $\exp(y\,7/365)$, where $y$ is the latest DGS1MO yield published strictly before entry. The two realized returns are computed from subsequent daily closes. We fund each hedge with its own model capital and evaluate~\eqref{eq:loss}. Inside the first-coordinate range we use~\eqref{eq:interpolation}; outside it we keep the holding at the nearest boundary. This extension is admissible but carries no solvency guarantee outside the support.

The 2026 exercise is a rolling chronological evaluation: no future price in an evaluation path enters the corresponding support or hedge construction. It was not preregistered, however, and the 45 ETF-period observations share only 15 entry dates. They are therefore not 45 independent observations and do not support a strong tail-risk inference. The 361 quoted contracts above form a separate sample; their observed option premiums are not used in this path evaluation.

\subsection{Numerical verification}
We check the numerical implementation against independent optimization formulations and deterministic test cases.
For every historical contract, each of five support specifications and both short-sale limits is solved by two different formulations: an enumeration of the affine loss pieces and a transaction-cost epigraph programme. Their maximum value difference over the 3,610 pairs of solutions is $1.53\times10^{-16}$ in normalized stock-price units. The largest primal--dual gap is $6.94\times10^{-17}$. The original extreme-product values are recovered contract by contract. Its equality with the two-endpoint tree and the no-short-sale cash formula also hold to numerical precision.

The extension is additionally evaluated on deterministic interior grids. Its largest computed discounted deficit in the later-period models is $3.06\times10^{-16}$. These calculations check the implementation; the protection between grid points follows from Theorem~\ref{thm:finite}, rather than from the grid itself. A separate deterministic parameter check covers overlapping rectangles, three strikes, three transaction-cost levels and three short limits, and verifies the shortfall bound. The shared-price example is checked with exact rational arithmetic. An independent multiperiod epigraph solver also compares the endpoint construction of Theorem~\ref{thm:boxes} with midpoint-refined trees in 24 deterministic three-period examples, with maximum value difference $9.72\times10^{-17}$. A step-by-step reproduction protocol for the numerical and deterministic checks is provided in Supplementary Appendix B.

\subsection{Capital requirements and support effects}

We first compare the initial superhedging capital across the different support specifications and short-sale constraints.
Table~\ref{tab:capital} reports the pooled historical values. Under bounded short sales, the extreme product requires 416.95 bp on average, compared with 97.14 bp for the median product. Under the prohibition of short sales, the corresponding values are 1433.94 and 353.86 bp. The resulting short-sale difference increases by 760.26 bp.

\begin{table}[htbp]\centering\small
\caption{The table reports historical mean capital and the short-sale difference, in basis points of the entry ETF price.}
\label{tab:capital}\begin{tabular}{lrrrr}
\toprule
Support & $n$ & Bounded short sales & No short sales & Difference \\
\midrule
Median product & 361 & 97.14 & 353.86 & 256.72 \\
Extreme product & 361 & 416.95 & 1433.94 & 1016.98 \\
Paired ranges & 361 & 414.86 & 1422.90 & 1008.04 \\
Conditional ranges & 361 & 390.03 & 1364.57 & 974.54 \\
\bottomrule
\end{tabular}

\end{table}

Corollary~\ref{cor:product} makes the interpretation precise: the extreme four-state calculation is exactly a continuous-range product calculation. The two middle states make no contribution to its value. Proposition~\ref{prop:multi} and the minimal-path remark following it explain the no-short-sale column. For each of the 361 contracts, all five support specifications used in the calculations contain a componentwise minimal endpoint path satisfying $s_*\le R_0$ and $g_*\le R_1$. The linear-programming capital and the corresponding cash-only value agree to within $1.12\times10^{-12}$ bp in all 1,805 support--contract combinations. Thus the no-short-sale capital in these calculations is the discounted cash requirement along the minimal path, attained by a cash-only strategy.

Removing the intermediate exercise constraints changes bounded-short-sale capital in the extreme product by only 1.05 bp on average, and no-short-sale capital by zero. These observations do not support a claim that early exercise is the main economic source of the capital differences. The exercise obligations remain part of the stated claim; support and position constraints are the principal drivers in this sample.

We next isolate the effect of conditional continuation ranges by comparing supports constructed from the same marginal return pairs.
The paired product in~\eqref{eq:paired} separates the small endpoint-sample change from the conditional-range change. Relative to the original full-window extreme product, it lowers mean bounded-short-sale capital by 2.10 bp and no-short-sale capital by 11.04 bp. The subsequent comparison uses exactly these paired marginal ranges and changes only which continuations are permitted after each first-return sign.

\begin{table}[htbp]\centering\small
\caption{The table reports the capital reduction from paired product ranges to conditional ranges, in basis points.}
\label{tab:dependence}\begin{tabular}{lrrrr}
\toprule
ETF & $n$ & $\pi_1(\Omega_R)-\pi_1(\Omega_C)$ & $\pi_0(\Omega_R)-\pi_0(\Omega_C)$ & Interaction \\
\midrule
SPY & 119 & 28.10 & 31.77 & 3.68 \\
QQQ & 122 & 20.56 & 50.89 & 30.33 \\
IWM & 120 & 25.93 & 92.23 & 66.29 \\
All & 361 & 24.83 & 58.33 & 33.50 \\
\bottomrule
\end{tabular}

\end{table}

Table~\ref{tab:dependence} shows that both capital levels decrease under $\Omega_C\subset\Omega_R$, as they must. The pooled reductions are 24.83 bp with bounded short sales and 58.33 bp without short sales. The difference between these reductions is 33.50 bp. On the 361 contract comparisons, the interaction in~\eqref{eq:interaction} is positive for \NumPositive{}, negative for \NumNegative{} and within $10^{-6}$ bp of zero for \NumZero{}. The common boundary and its union of continuations are retained throughout.

For a descriptive assessment of date dependence, we resample circular blocks of four ordered entry dates, carrying all ETFs at a selected date together. The 2.5th--97.5th percentiles from 2,000 replicates are $[15.17,35.31]$ bp for the bounded-short-sale capital reduction, $[39.28,77.98]$ bp for the no-short-sale reduction and $[7.33,59.32]$ bp for their interaction. We repeat this calculation with block lengths two and eight; Supplementary Appendix D reports the resulting intervals. The intervals widen with the block length, and the lower endpoint for the interaction is close to zero at length eight. The historical sample has already been used in model development, and stationarity assumptions for inferential coverage have not been established. We therefore use all these intervals as descriptive resampling summaries, not as confidence intervals for a population parameter.

The conditional support also depends on the cut-off used to partition the first returns. Supplementary Appendix C repeats the calculation with cut-offs at the 25th, 50th and 75th empirical quantiles of the 51 first-coordinate returns in each window. The average capital reduction remains positive for both position regimes, but its magnitude changes with the cut-off. It ranges from 17.10 to 22.36 bp under bounded short sales and from 25.12 to 127.12 bp without short sales. The split at gross return one used in the main analysis gives reductions of 24.83 and 58.33 bp, respectively. Thus these checks support a reduction in capital across the tested partitions, but not a cut-off-independent magnitude. The split at one is a transparent specification, not an estimated optimum.

The mixed contract-level signs show that a universal positive interaction cannot be inferred from support inclusion. The magnitude of the average capital reduction must also be considered together with the loss of protection outside the smaller support.

\subsection{Strategy selection and historical shortfalls}
We report two path exercises separately from the 361 observed option contracts used in the capital comparison. The first is a retrospective extension over 2020--2025. Candidate entries are every second Friday from January 3, 2020 to December 19, 2025; each hedge is rebalanced after seven days and matures after fourteen. We exclude missing scheduled closes, dividend-crossing periods, insufficient training histories and entries lacking a Treasury yield in the preceding seven days. The archived exclusion file lists every omitted case. Each support uses only the 52 completed weekly returns available at entry, and the interest rate is strictly prior to entry. The resulting extension contains 355 ETF-period observations on 132 dates. It is not a holdout test: the period overlaps the data used in developing the support specifications, and the observations share market dates across ETFs.

The second exercise is a later chronological evaluation over January 2--October 9, 2026. It contains 45 ETF-period observations on 15 common dates, as described in Section~\ref{sec:empirical}. The 2026 training windows end before their corresponding entry dates, but the exercise was not preregistered and the observations are clustered by date. Both path exercises use the hypothetical at-the-money claim $k=1$; neither uses the premiums of the 361 quoted options. They assess the behavior of specified hedges on realized ETF paths, not the fit of an option-pricing model.

All positions in Tables~\ref{tab:selection}--\ref{tab:face} follow the minimum-absolute-position and lexicographic rule. Capital is computed by the original linear programme; changing the rule for selecting positions does not change that minimum. Numerical feasibility is checked separately. A positive loss is counted only when it exceeds $10^{-4}$ bp. The loss is the conservative discounted exercise deficit in~\eqref{eq:loss}, not observed trading profit or actual option assignment.

\begin{table}[htbp]\centering\footnotesize
\caption{The table reports capital and own-funded losses for selected hedges on realized ETF paths, in basis points.}
\label{tab:selection}\begin{tabular}{lllrrrrr}
\toprule
Period & Position & Support & $n$ & Capital & Losses & Mean loss & Max. loss \\
\midrule
2020-2025 & SA & Product & 355 & 414.07 & 18 & 4.75 & 359.09 \\
2020-2025 & SA & Conditional & 355 & 388.91 & 25 & 6.59 & 399.95 \\
2020-2025 & NS & Product & 355 & 1426.11 & 6 & 5.69 & 611.92 \\
2020-2025 & NS & Conditional & 355 & 1368.05 & 7 & 6.72 & 655.82 \\
2026 & SA & Product & 45 & 321.87 & 1 & 0.04 & 1.94 \\
2026 & SA & Conditional & 45 & 283.49 & 1 & 1.17 & 52.43 \\
2026 & NS & Product & 45 & 1071.15 & 0 & 0.00 & 0.00 \\
2026 & NS & Conditional & 45 & 1047.25 & 0 & 0.00 & 0.00 \\
\bottomrule
\end{tabular}

\par\smallskip\begin{minipage}{.97\linewidth}\footnotesize
SA permits positions in $[-1,2]$; NS permits positions in $[0,2]$. Mean losses include zero-loss paths. Both periods use hypothetical at-the-money puts and archived market prices. The 361 quoted contracts are a separate capital calculation.
\end{minipage}\end{table}

Table~\ref{tab:selection} shows that the smaller conditional support reduces capital but can increase losses. In particular, the historical extension supplies substantially more adverse paths than the short 2026 interval. These results do not establish that conditional ranges improve risk protection, and no superiority claim is made for the fitted support.

\begin{table}[htbp]\centering\footnotesize
\caption{The table reports losses for selected hedges after equalizing their initial funding, in basis points.}
\label{tab:funding}\begin{tabular}{lllrrrr}
\toprule
Period & Position & Support & $n$ & Losses & Mean loss & Max. loss \\
\midrule
2020-2025 & SA & Product & 355 & 18 & 4.75 & 359.09 \\
2020-2025 & SA & Conditional & 355 & 23 & 6.16 & 387.29 \\
2020-2025 & NS & Product & 355 & 6 & 5.69 & 611.92 \\
2020-2025 & NS & Conditional & 355 & 6 & 5.69 & 611.92 \\
2026 & SA & Product & 45 & 1 & 0.04 & 1.94 \\
2026 & SA & Conditional & 45 & 1 & 0.55 & 24.96 \\
2026 & NS & Product & 45 & 0 & 0.00 & 0.00 \\
2026 & NS & Conditional & 45 & 0 & 0.00 & 0.00 \\
\bottomrule
\end{tabular}

\par\smallskip\begin{minipage}{.97\linewidth}\footnotesize
For each period and position regime, both selected hedges receive the larger of their two minimum capitals. Stock holdings are unchanged. Mean losses include zero-loss paths. SA permits positions in $[-1,2]$; NS permits positions in $[0,2]$.
\end{minipage}\end{table}

The equal-funding comparison is now reported for both position regimes. Under NS, the selected portfolios have zero stock holdings for every evaluation period. The equal-funded loss summaries therefore coincide across the two supports within each period: the support changes minimum capital, but the cash top-up leaves the selected cash-only positions unchanged.

\begin{table}[htbp]\centering\footnotesize
\caption{The table reports pathwise variation in losses over the set of minimum-capital strategies, in basis points.}
\label{tab:face}\begin{tabular}{lllrrr}
\toprule
Period & Position & Support & Mean width & Max. width & Sensitive paths \\
\midrule
2020-2025 & SA & Product & 0.008 & 3.003 & 1 \\
2020-2025 & SA & Conditional & 1.681 & 127.143 & 13 \\
2020-2025 & NS & Product & 10.617 & 979.315 & 10 \\
2020-2025 & NS & Conditional & 10.717 & 819.873 & 11 \\
2026 & SA & Product & 0.000 & 0.000 & 0 \\
2026 & SA & Conditional & 0.000 & 0.000 & 0 \\
2026 & NS & Product & 2.058 & 92.612 & 1 \\
2026 & NS & Conditional & 4.301 & 193.538 & 1 \\
\bottomrule
\end{tabular}

\par\smallskip\begin{minipage}{.97\linewidth}\footnotesize
For each path, the width is the maximum minus the minimum loss over all minimum-capital portfolios. A path is sensitive when this width exceeds $10^{-3}$ bp. The endpoints are optimized separately by path and need not be attained by one portfolio across all paths. The calculations use a $10^{-10}$ feasibility tolerance.
\end{minipage}\end{table}

For a fixed evaluation path, write
\[
\Delta Z(s,g)=
\max_{h\in K_*}Z_{x_*}(h;s,g)
-\min_{h\in K_*}Z_{x_*}(h;s,g).
\]
Table~\ref{tab:face} reports the mean and maximum of this width over the evaluation paths. It complements the selected-portfolio losses in Tables~\ref{tab:selection}--\ref{tab:funding}: a small loss for the selected hedge does not imply that every minimum-capital hedge has a similar loss. The pathwise extrema are diagnostics; they do not define a single strategy that attains all maxima simultaneously.

For the QQQ period beginning October 9, 2026, the common selection rule gives losses of 1.94 bp on the product support and 52.43 bp on the conditional support. Over all minimum-capital portfolios, the respective attainable ranges are $[1.94,1.94]$ and $[52.43,52.43]$ bp. With equal initial funding, the selected conditional hedge loses 24.96 bp. For this QQQ path the two endpoints of each range agree to the reported precision: its unfavorable comparison persists across minimum-capital portfolios. Other paths do have different attainable losses, as indicated by the sensitive-path counts. The range endpoints for different paths need not be achieved by the same strategy.

These calculations use the nearest-boundary position after a first-return exit. Proposition~\ref{prop:loss} applies only while the first return remains in the fitted range. All realized path losses are nevertheless computed directly from the wealth equations. No bound for first-return exits or statistical coverage guarantee is inferred from the finite-tree theorem.

\section{Conclusion}\label{sec:conclusion}

This paper studies robust superhedging of physically settled puts under proportional transaction costs, stock-position constraints, and model uncertainty. We establish an exact finite representation of the continuous-support superhedging problem when the return support is a finite union of boxes. For product supports, superhedging capital depends only on the endpoints. Under the lower-path condition, a short-sale prohibition makes a cash-only hedge optimal.

The empirical results show that conditional return supports reduce superhedging capital but need not reduce hedging losses outside the support, even under equal funding. The interaction between support specifications and short-sale constraints has both signs across contracts. These results suggest that support calibration should account for both the frequency of support exits and the magnitude of the resulting losses.

Future research may extend the finite representation beyond unions of return boxes and establish statistical error bounds for superhedging capital and hedging strategies.

\appendix

\section{A negative interaction on nested product supports}\label{app:negative}
The following parameters give a negative interaction. Set
\[
k=1.08,\ R_0=1.005,\ R_1=1.002,\ \lambda=10^{-4},\ U=2,
\]
and let $G_m=\{0.832,1.026\}$ and $G_e=\{0.819,0.832,1.026,1.415\}$. Write $\pi_\rho(G)$ for $\pi_\rho(G\times G)$. The constant holdings $-1$ on $G_m$ and $0$ on $G_e$ give
\[
\pi_1(G_m)<0.074727,\qquad \pi_0(G_e)<0.406457.
\]
A single affine constraint at $(s,g,a,e,z,v)=(0.832,0.832,1,1,1,1)$ gives $\pi_0(G_m)>0.385145$. For $G_e$, use the multipliers in Table~\ref{tab:dual-multipliers}.
\begin{table}[H]\centering\small
	\caption{The table lists the dual multipliers used to bound the superhedging value on $G_e$.}
	\label{tab:dual-multipliers}
	\begin{tabular}{rrrrrrr}\toprule
		$s$&$g$&$a$&$e$&$z$&$v$&$q$\\\midrule
		0.819&0.819&1&$-1$&$-1$&1&0.476898796717\\
		0.819&1.415&0&$-1$&$-1$&$-1$&0.211168796739\\
		1.415&0.832&0&$-1$&1&$-1$&0.038300175452\\
		1.415&1.026&0&$-1$&1&1&0.273632231092\\\bottomrule
	\end{tabular}
\end{table}
Their sum is one. Exact rational substitution gives $\pi_1(G_e)>0.193838$. Therefore
\[
[\pi_0(G_e)-\pi_1(G_e)]-[\pi_0(G_m)-\pi_1(G_m)]
<0.406457-0.193838-0.385145+0.074727<-0.0977.
\]
The constants are a mathematical construction, not market observations. The rational-check script is included separately from the empirical code.

\section{Reproduction protocol}\label{app:reproduce}
The archived input extraction matches 361 original quoted contracts. The retrospective selection audit uses 400 ETF periods in total, with four support--position configurations per period. It includes all 45 later-period observations and a separate 355-period historical extension. For each of the 361 quoted contracts, the capital calculation evaluates the median product, the original extreme product, its two-endpoint reduction, the product of paired marginal ranges and the conditional support. Five supports times two holding regimes give 3,610 affine programmes, each checked against an independent epigraph programme. The path-deletion and exercise-removal calculations are separate diagnostics.

In the independent epigraph implementation, initial and rebalance cash costs are separate variables bounded below by their bid and ask linear pieces. 
The liquidation inequalities are required for both bid and ask pieces.
Both formulations use a single stock position at each distinct observed first price.

The public-data calculation uses 21 scheduled entries per ETF, excludes six per ETF according to the stated rules, and evaluates both supports and both position limits on the 45 retained ETF periods. Intermediate positions at non-node prices follow~\eqref{eq:interpolation}. Realized shortfalls use~\eqref{eq:loss} funded by each model's own capital. The archive contains exclusions and individual losses, including the unfavorable QQQ result.

Run \path{analyse.py} and \path{build_assets.py} to reproduce the capital tables. Then run \path{selection_audit.py} followed by \path{build_selection_assets.py} to reproduce the strategy comparisons. The scripts \path{verify_mathematics.py} and \path{verify_multiperiod.py} check the deterministic constructions. Run \path{sensitivity_v34.py} to reproduce the alternative cut-off, block-length and minimal-path checks. Compile this source with pdfLaTeX twice. No network access is required for these steps. The optional \path{download_public.py} retrieves fresh public source responses; the recorded hashes identify the snapshot used here. The optional original-source extraction script expects the author's full uploaded archives and records source-member hashes.

\section{Sensitivity to the first-return cut-off}\label{app:cutoff}
The main conditional support divides the first-return observations at gross return one. We assess the dependence of the capital comparison on this choice by replacing one with the 25th, 50th and 75th empirical quantiles of the 51 first-coordinate returns in each training window. For a cut-off $\tau$, the two groups are $\{i:r_i<\tau\}$ and $\{i:r_i\ge\tau\}$; each group's observed second returns determine the corresponding closed continuation interval. The two rectangles share the boundary $\tau$, where one position must cover both continuation sets. The quantile levels are fixed across contracts, while the numerical cut-off is computed separately from each training window. The group sizes are 13 and 38, 25 and 26, and 38 and 13, respectively.

Table~\ref{tab:cutoff-sensitivity} reports the mean capital reduction relative to the paired product support and the number of contracts with a strictly positive reduction. All four cut-offs, including the main split at one, give positive pooled reductions under both position regimes. The magnitudes are not invariant: the no-short-sale reduction is particularly sensitive to the lower quantile split. This is why the main empirical result is interpreted as a comparison under a specified support construction, rather than as evidence that one conditional partition is statistically optimal.

\begin{table}[htbp]\centering\small
	\caption{The table reports capital reductions under alternative cut-offs for the first return, in basis points.}
	\label{tab:cutoff-sensitivity}
	\begin{tabular}{lrrrr}
		\toprule
		First-return cut-off & SA mean saving & SA positive & NS mean saving & NS positive \\
		\midrule
		25th percentile & 22.36 & 280 & 127.12 & 232 \\
		50th percentile & 21.96 & 242 & 45.19 & 117 \\
		75th percentile & 17.10 & 212 & 25.12 & 66 \\
		Gross return 1.00 & 24.83 & 263 & 58.33 & 138 \\
		\bottomrule
	\end{tabular}
	
	\par\smallskip\begin{minipage}{.97\linewidth}\footnotesize
		Mean savings are computed over 361 contracts relative to the paired product support. SA denotes $[-1,2]$ stock positions and NS denotes $[0,2]$. The positive columns count contracts with a reduction greater than $10^{-6}$ bp. Quantile cut-offs are empirical quantiles of the 51 first-coordinate returns in each training window.
	\end{minipage}
\end{table}

\section{Sensitivity to the block length}\label{app:block}
We repeat the circular block resampling in Section~\ref{sec:empirical} with block lengths two, four and eight. Each resampled date carries all ETF observations recorded on that date. We use 2,000 replicates and the same random seed for each block length. Table~\ref{tab:block-sensitivity} reports the 2.5th and 97.5th percentiles of the resampled means. These intervals describe sensitivity to the resampling design; they are not inferential confidence intervals.

\begin{table}[htbp]\centering\small
	\caption{The table reports descriptive resampling intervals for alternative block lengths, in basis points.}
	\label{tab:block-sensitivity}
	\begin{tabular}{lccc}
		\toprule
		Block length & SA reduction & NS reduction & Interaction \\
		\midrule
		2 & [17.69, 32.39] & [44.40, 73.43] & [13.49, 53.62] \\
		4 & [15.17, 35.31] & [39.28, 77.98] & [7.33, 59.32] \\
		8 & [12.41, 38.46] & [36.19, 84.43] & [0.63, 67.16] \\
		\bottomrule
	\end{tabular}
	
	\par\smallskip\begin{minipage}{.97\linewidth}\footnotesize
		Each interval is based on 2,000 circular block replicates over 133 ordered entry dates, retaining all ETFs at each sampled date. SA and NS denote bounded-short-sale and no-short-sale capital reductions. The interaction is the difference between these two reductions.
	\end{minipage}
\end{table}

\section{Historical contract-screening audit}\label{app:screening}
The archived selection rule and the retained-record audit are distinct. The archived protocol specifies the first-Friday-of-year schedule with fourteen-day steps, a fourteen-calendar-day expiry, a call--put pair at a common strike within 0.5\% of the entry ETF close, positive bids, non-crossed bid--ask spreads, positive displayed sizes, positive open interest, and exclusion of holding periods crossing recorded ex-dividend dates. The retained put-side extract allows direct verification of the put quote, maturity, moneyness, schedule, open-interest, and dividend checks. It does not contain the matched call records and cannot establish which of several eligible strikes was chosen.

The schedule-level reconstruction gives 157 candidate entry dates for each ETF, or 471 ETF-date slots. Of these, 361 contain a retained put record: 119 SPY, 122 QQQ, and 120 IWM. The remaining 110 slots are classified by the following priority rule: 21 have no entry close, 21 have no expiry close, 64 cross a recorded ex-dividend date, and four have both closes and no recorded dividend crossing but no retained option record. The last four cannot be assigned to a specific quote or pairing filter from the preserved material. These counts are a date-level audit; they are not a candidate-by-candidate rejection log.

The file \path{contract_selection_audit_v36.csv} lists each retained put, the checkable filter outcomes, the source archive and Parquet member, the member hash, and the source row count. The file \path{scheduled_entry_date_log_v36.csv} lists all 471 scheduled ETF-date slots and the reconstructed date-level status. All 361 retained puts pass every checkable criterion stated above. The matched call side and the strike tie-break remain unverified. We therefore do not claim that the complete historical selection can be regenerated from the retained put extract alone.

\begingroup\small\setlength{\bibsep}{2pt}

\endgroup
\end{document}